\documentclass[]{interact}
\usepackage{url}

\usepackage{epstopdf}
\usepackage{subfigure}

\usepackage[numbers,sort&compress,merge]{natbib}
\bibpunct[, ]{(}{)}{,}{n}{,}{,}

\theoremstyle{plain}

\theoremstyle{definition}

\theoremstyle{remark}

\begin{document}

\articletype{ARTICLE TEMPLATE}

\title{Children as Co-Researchers in Air Quality Monitoring: A Four Stage Citizen Science and Co-Design Approach}

\author{
\name{Thomas Johnson\textsuperscript{a}\thanks{ T.Johnson. Email: thomas.johnson@ntu.ac.uk} and Katrin Wilhelm\textsuperscript{b,c}}
\affil{
\textsuperscript{a}Department of Computer Science, School of Science and Technology, Nottingham Trent University, Clifton Lane, Nottingham, NG11 8NS;
\textsuperscript{b}School of Geography and the Environment, University of Oxford, South Park Rd, Oxford, OX1 3QY;
\textsuperscript{c}Department of Psychiatry, University of Oxford, Warneford Ln, Oxford, OX3 7JX;
}}

\maketitle

\begin{abstract}
Citizen science offers a powerful framework for engaging communities in scientific inquiry, yet its application with younger children remains under-explored. This study examines how citizen science can be combined with a co-design approach to involve primary school children in monitoring air quality in their own school environment. Following a four-stage process, education, co-design, co-development and action, a cohort of over 30 co-researchers aged 7–11 helped design, build and deploy DIY air quality monitoring devices, and interpreted the resulting data. In doing so, the children contributed not only to data gathering but also to design decisions, the prioritisation of local pollutants and the interpretation of findings, positioning them as active knowledge contributors rather than only participants. The findings highlight the importance of scaffolding, creative facilitation and valuing children's perspectives in citizen science design. This study contributes to emerging discussions on participatory methods in education and the democratisation of science.
\end{abstract}

\begin{keywords}
Citizen Science; Co-Design; Urban Environment; Air Quality; Co-Researchers
\end{keywords}

\section{Introduction}
Urban environments are increasingly shaped by complex socio-environmental challenges, with human activity playing a central role in driving air quality, noise, overcrowding and rising temperatures \cite{Kuddus2020, Geetha2020}. These pressures are intensifying, and contribute to a growing body of evidence linking urban living conditions to both physical and mental health impacts, particularly for children and young people \cite{Anderson2012, Johnson2023Computational, Sweileh2018}. 

Young children are particularly susceptible to the health impacts of air pollution because of their developing respiratory systems and the environments they routinely occupy, including schools and journeys to and from school \cite{WHO2018A}. In 2020, a landmark inquest before the UK Coroner’s Court concerned a nine-year-old girl who had been exposed to levels of nitrogen dioxide (NO2) and particulate matter (PM) pollution exceeding World Health Organization (WHO) guidelines during her daily walk to school. Tragically, her death was officially linked to air pollution exposure and is the first ruling of its kind in the UK (if not the world) \cite{TheGuardian}. 

At the same time, young people experience neighbourhood environments in distinctive ways through their daily journeys, play and schooling, providing forms of local environmental knowledge that are often absent from conventional monitoring \cite{Kim20}. Although air-quality monitoring provides valuable information about environmental exposures, it does not always reflect how children experience pollution in their daily lives. Participatory approaches can complement existing monitoring by incorporating children's knowledge of the places they use and the routes they travel, alongside route-specific exposure data \cite{Mussehl2023}. Increasing recognition of young people as contributors to environmental knowledge and action has therefore supported a broader shift towards more inclusive and participatory approaches to environmental monitoring and decision-making \cite{Ballard2024}. 

Citizen science initiatives that incorporate co-design benefit from increased relevance, usability, and wider community participation and  ownership \cite{ScienceCitizen2021, ScienceCommunication2021}. Citizen science involves public participation in scientific research, but increasing attention has shifted from participation as mere data collection to involvement in shared knowledge production and decision making. Co-design, therefore, is extended through positioning participants as active knowledge contributors whose lived experience can shape research questions, technological development, data collection, and analysis, although the extent of such contributions should be demonstrated rather than assumed \cite{Singh25}. 

Both citizen science and co-design have emerged as promising frameworks for engaging communities in the development of digital tools that not only capture environmental data but also reflect the lived experiences of those most affected. In this work the use of citizen science coupled with an iterative co-design process was adopted to not only achieve one specific air quality monitoring design; instead, a variety of devices was expected to be proposed to suit the needs of all potential users including those who may experience a wide range of limitations \cite{Satterthwaite24}. This approach aimed to investigate the following research questions:

\begin{enumerate}
    \item Can DIY air quality monitoring devices support primary school children in investigating outdoor pollution and generating contextually meaningful  insights?
    \item How can co-design position primary school children as active knowledge contributors to the development and deployment of environmental monitoring systems?
\end{enumerate}

In addressing these questions, the paper reports the full cycle of a school-based citizen science project: from problem framing and device design through deployment, data interpretation and community dissemination.

The major contributions of this paper are listed as follows:

\begin{enumerate}
    \item Introduces a real-world citizen science methodology to engage over 30 children aged 7–11 in environmental monitoring within a primary school setting. By situating the research in a real-world educational environment, this work captures authentic interactions, routines, and contextual factors that influence children's engagement with technology and environmental issues.

    \item Employs a participatory co-design approach to position children, including those from socio-economically disadvantaged backgrounds, as producers of environmental knowledge, foregrounding local observations and priorities that researcher-led monitoring may otherwise overlook, to promote inclusive engagement and more equitable approaches in environmental and technological inquiry.

    \item Advances child-centric design in environmental monitoring by recognising and incorporating the unique ways children observe, interpret, and respond to air quality issues.

\end{enumerate}

The remainder of this paper is organised as follows: Section 2 reviews related work on citizen science and co-design, including co-design with primary school children; Section 3 describes the citizen science co-design methodology; Section 4 details the implementation of the four stages; Section 5 reports the findings; Section 6 discuses their contributions in relation to the research questions; and Section 7 concludes this work. 

\section{Related Work \& Background}
\subsection{Citizen Science and Environmental Monitoring} 
Citizen science has become an increasingly popular research approach in environmental science, enabling members of the public to contribute to real-world issues \cite{Ballard2024}, \cite{Fraisl2022}.

Numerous studies have demonstrated the breadth of citizen science applications in environmental research. For example, a review by \cite{Ballard24} reviewed over 100 community and citizen science projects that highlight their key role in fostering environmental stewardship,  scientific literacy and community connectedness. Similarly, research has explored how citizen science has been instrumental in monitoring biological invasions, particularly through the early detection of non-indigenous species. These projects not only expand the spatial and temporal reach of scientific data collection but also engage diverse publics in addressing pressing ecological challenges \cite{Encarnacao21}. 

Citizen science can have a significant positive impact on communities as seen through studies conducted through the Breathe London Communities Programme \cite{Catherine21}. This approach distributed over 400 real-time air quality monitoring sensors to over 60 community groups across London between 2021 and 2023. The initiative enabled communities to select sensor locations based on local knowledge, thereby contextualising data collection and redistributing decision-making power in air quality governance. This work not only democratised access to environmental data but also facilitated actionable insights that informed local policy interventions, illustrating how citizen science can be embedded within institutional frameworks to address environmental justice and urban health disparities. 

\subsection{Co-design and its Integration with Citizen Science}
Co-design is a collaborative design practice that intentionally involves stakeholders as active contributors throughout the design process \cite{Slattery2020}, \cite{Zelenko2021}, \cite{woodward2021}. At its core it prioritises shared decision-making, mutual learning and the integration of shared perspectives to ensure that design outcomes are grounded in the lived experiences and needs of those most affected. Rather than treating participants as subjects of design, co-design positions them as 'experts of their experience', fostering a sense of ownership and relevance in the resulting solutions \cite{Sanders2008}. 

Co-design and citizen science share a common ethos of participatory engagement, making their integration a powerful approach to addressing complex societal and environmental challenges. While citizen science traditionally focuses on public participation in data collection and analysis, co-design extends this participation into the design and development of the tools, processes, and systems used within these projects \cite{ScienceCitizen2021}. This shift is particularly important when working with children, whose local knowledge, everyday experiences and priorities may differ substantially from those assumed by adult researchers. Rather than improving engagement alone, participatory co-design can improve the contextual relevance and usability of environmental monitoring systems \cite{Kim20}, and youth-focused citizen science has been associated with strengthened participant agency within the research process \cite{Ballard2017}.

\subsection{Co-designing with Primary School Children}
Co-designing with primary school children has been shown to foster deeper engagement and wellbeing by positioning children as active contributors to their learning environments. A study \cite{Black2025} involved children aged 7-11 in a longitudinal participatory research project that explored how their voices could influence curriculum planning in a socially divided context. Through sustained dialogue and observation, the children co-designed seven recommendations that emphasised the importance of autonomy, emotional safety, and collaborative learning. The study demonstrates that when children are treated as co-designers rather than passive recipients, the resulting educational strategies are more attuned to their needs and more likely to support their wellbeing. 

While co-design has been widely adopted in educational technology and participatory research, its application within the primary school environment, particularly in the context of citizen science remains limited. Primary schools offer a unique environment for co-design where students, teachers and researchers can collaboratively engage in the development of tools and processes that reflect both scientific goals and educational needs \cite{Hansen2017}. 

In a recent study \cite{Tay-Lim2013}, participatory drawing and co-design methods enabled children to express their perspectives in ways that traditional adult-led approaches often miss. By engaging children as equal partners in the research process, the study revealed rich, and authentic insights into their lived experiences. This highlights the value of creative, child-centred methodologies in making research more inclusive, responsive and meaningful for children aged 7-11. 

Despite the growing interest in participatory environmental monitoring, there remains a gap in research exploring how co-design can be systematically applied to the development of DIY air quality monitoring devices. Most existing studies focus on either the technical performance of sensors or the outcomes of citizen science, with limited attention to the design processes that shape these tools. This study addresses this gap by examining the co-design process through which a DIY air quality monitoring device was developed, including how participant perspectives informed and shaped design decisions.

\section{Methodology}
\subsection{Context}
In this citizen science study, we have adopted a participatory design approach to explore perceptions and understanding of local air quality in an urban environment. This methodological decision involves active participation of all users in the design, development, and analysis of the system, ensuring that the resulting product is accessible and user-centric. Their inclusion is based on the assumption that their participation will not only enhance the quality of the final product but also enrich their own learning experiences. 
\newpage

The process was conducted over the course of one academic year (September 2024 to September 2025), with each stage facilitated by the same primary researcher in collaboration with experienced school teachers. All participants, children aged between 7-11 years old and their teachers are members of a local primary school establishment in Clifton, Nottingham. Importantly, in this work the teachers and children's roles are not as 'research subjects' but instead are 'co-researchers'. This approach is in line with other participatory research,  and recognises that children and teachers hold everyday knowledge of the school environment that is directly relevant to monitoring it. In practice, co-researchers contributed to framing design decisions, interpreting emerging findings and refining subsequent activities, rather than acting solely as data providers  \cite{harris2022}. 

\begin{figure}
\centering
  \includegraphics[width= 12cm]{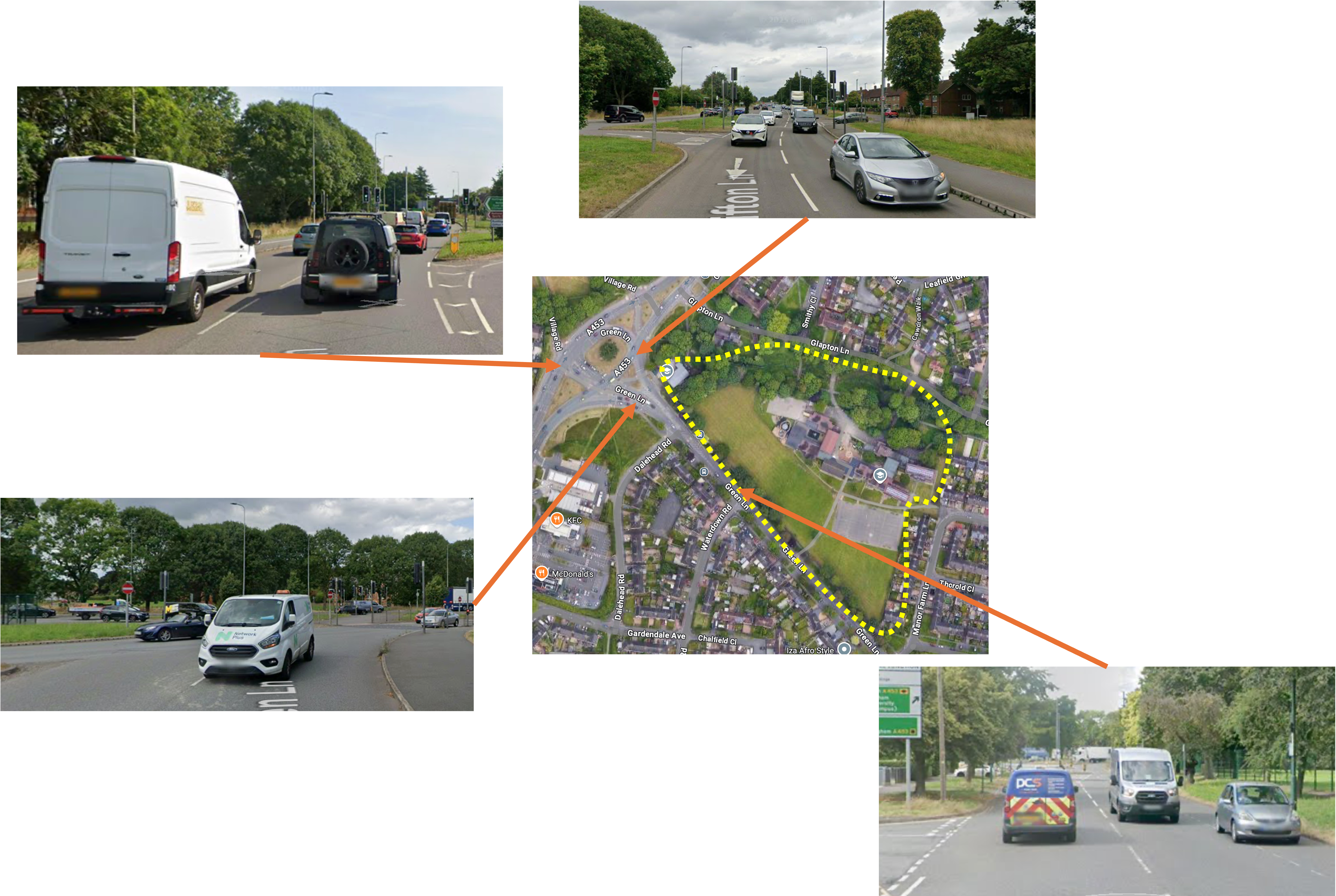}
  \caption{
  Project selected location, highlighting the investigated school environment in relation to the A453. The dotted line on the map indicates the school's perimeter, outlining the full extent of the site under consideration}
  \label{fig:schoolLocation}
\end{figure}

The school was selected because of its immediate proximity to a major relief road in Nottingham that has recently undergone widening, with detrimental impacts on local air quality \cite{Highways2025}. We have also conducted several previous studies in the area surrounding the road and the primary school \cite{Johnson2023Computational}. Figure \ref{fig:schoolLocation} shows the school boundary (indicated by a yellow dotted line), the adjacent road, and four images of the surrounding environment.

It is also important to note that 12.7\% of the school's pupils live in areas ranked among the most deprived 5\% nationally, with an additional 12.7\% in the bottom 10\%, and 84.7\% residing in the most deprived 30\%. These socioeconomic factors were considered significant in shaping both the design process and the interpretation of the study’s findings. This socioeconomic context is particularly relevant given the potential for social disadvantage and exposure to traffic-related air pollution to intersect \cite{Highways2025}. These factors therefore informed both the design process and the interpretation of the study’s findings.

\subsection{The Co-design Approach}
\begin{figure}[]
\centering
  \includegraphics[width= 14cm]{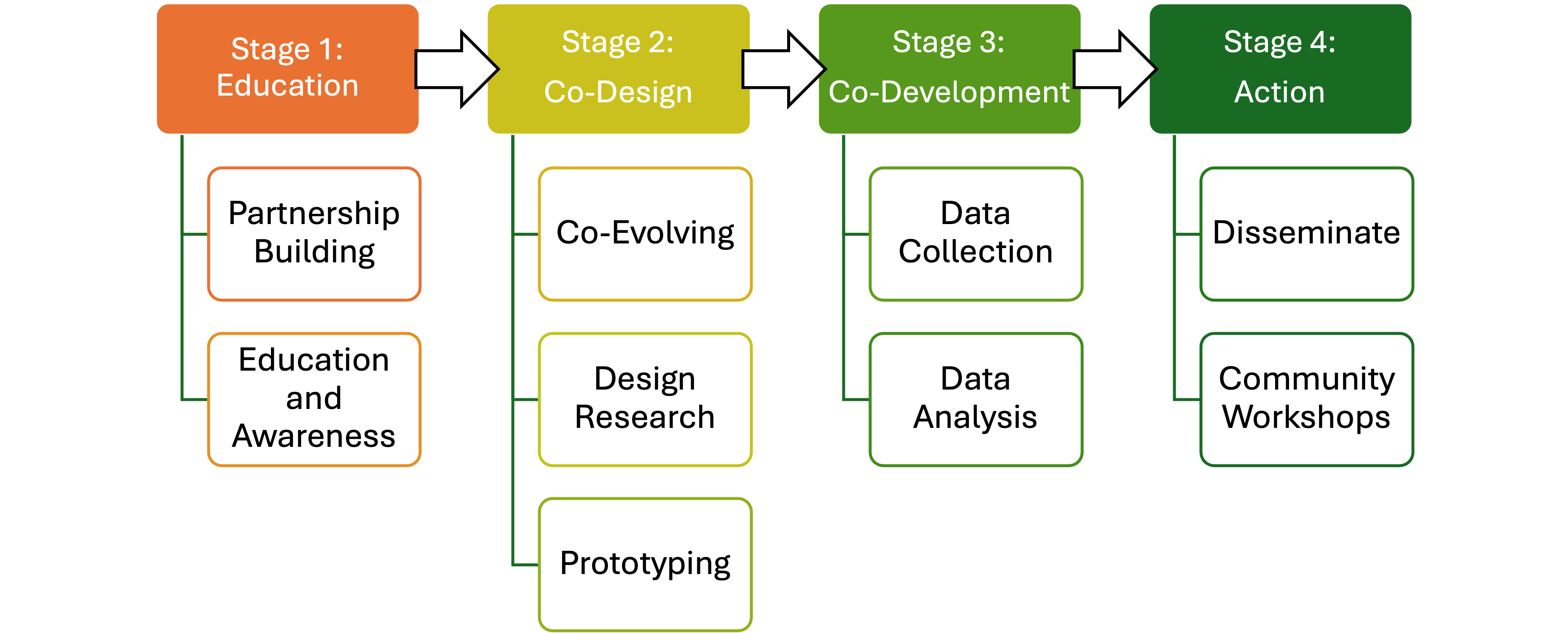}
  \caption{Four key stages of the co-design, citizen science research process employing (1) Education, (2) Co-Design, (3) Co-Development and (4) Action.}
  \label{fig:stages}
\end{figure}

In this study, we followed a four-stage co-design and citizen science approach, consisting of 1) Education, 2) Co-Design, 3) Co-Development and 4) Action as depicted in Figure \ref{fig:stages}. We devised the approach and outlined each stage of the study. However, this was not considered a linear process as studies progressed iteratively with co-researchers involved in decisions and the project design throughout all the four stages.

The education stage (Stage 1) is broken down into two key areas; 1) to build relationships with community partners including the selected school, environmental health teams at Nottingham City Council and researchers at Nottingham Trent University; and 2) education and awareness. 

The co-design stage (Stage 2) was predominately facilitated by an academic researcher. This stage involved a series of participatory workshops where the co-researchers collaboratively explored local air quality issues, conducted background research to understand the problem context, and began shaping their investigative approach. A major focus of this stage was the hands-on design and prototyping environmental monitoring boxes through iterative cycles of building, testing and refining their designs. 

The co-development (Stage 3) focuses on using the co-designed environmental monitoring systems, with co-researchers actively engaging in the collection and analysis of air quality data. Co-researchers took responsibility for managing the data collection processes such as recording contextual observations. The academic researcher (academic) continued to support the process in a facilitative role, by offering guidance on data handling and helping the co-researchers reflect on their findings. Data analysis was approached as a collaborative and exploratory process, working in teams to visualise, interpret and draw connections between air quality patterns and human activity. 

The action stage (Stage 4) focused on enabling the co-researchers to take ownership of their findings and engage directly with the wider community. This stage was led by the co-researchers, who designed and facilitated a community workshop with support from school staff and the academic researcher. The workshop served as a platform for students to present their air quality data, explain the monitoring process and share reflections on their research journey. The dissemination process was intentionally student-led with co-researchers shaping the format, content and delivery of the event to ensure it was accessible and relevant to their audience.

\section{Co-design Prototyping Workshop}
The co-design methodology is based on previous research \cite{Robinson24} adopted a participatory approach to co-design solutions for the monitoring of air quality within a primary school environment. Using the co-design approach shown in Figure \ref{fig:stages}, the following sections detail the practical implementation of the four-stage co-design process through a series of participatory workshops and activities as identified in the framework we are utilising Figure \ref{fig:stages}. 

\subsection{Stage 1: Education}
At the beginning of the citizen science co-design process, an introductory preparation phase was undertaken to introduce the project and establish its scope, aims and objectives. A whole-school assembly was used to introduce the project to over 300 children aged between 7 and 11 years. The session provided an overview of air quality monitoring activities undertaken both locally and nationally. Existing monitoring platforms, including Enviro-IoT \cite{JohnsonT2024} and AQMesh \cite{AQMesh}, were presented to demonstrate how environmental sensing technologies are used to collect and communicate air quality information.

Alongside the introduction to monitoring technologies, participants explored common air pollutants, their sources and their potential impacts on human health. Discussions were informed by local air quality reports and wider environmental research, encouraging participants to consider how air pollution may affect their local community. Nottingham City Council has identified particulate matter (PM$_{2.5}$ and PM$_{10}$) and nitrogen dioxide (NO$_2$) as pollutants of concern within the city \cite{NCC2023}. 

\subsection{Stage 2: Co-Design}
\subsubsection{Co-Evolving}
In this study, co-evolving refers to the iterative and reciprocal development of both the DIY air quality monitoring systems and the participants' understanding of air quality; not only in the broader UK context but also within the immediate locality of the primary school. We conducted this section over a period of 5 x 1-hour sessions in total. 

The first session began with a structured background research session, where co-researchers investigated current issues surrounding poor air quality in the UK, with a particular focus on Nottingham. They explored how air quality is monitored nationally and examined various types of monitoring cages used across the country. 

\subsubsection{Design Research}
\begin{figure}
\centering
  \includegraphics[width= 14.5cm]{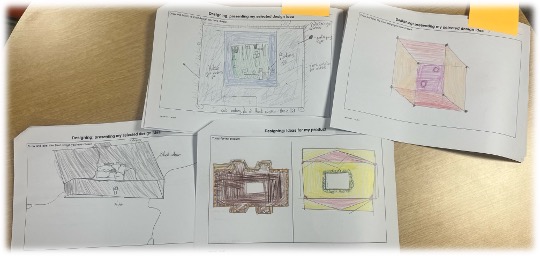}
  \caption{Initial sketched prototypes developed by co-researchers following a structured three-step design process.}
  \label{fig:three-step}
\end{figure}

To explore the co-researchers' creative engagement with the design process, a series of design research activities were conducted to help co-researchers translate their ideas into low-fidelity designs. These activities focused on visualising and refining the form and function of air quality monitoring boxes suitable for their school environment. Using drawing templates and visual prompts, co-researchers sketched out their initial ideas, considering aspects such as shape and size. Each co-researcher created three different design ideas, encouraging them to explore a range of possibilities. The initial sketched designs of this process is depicted at Figure \ref{fig:three-step}. 

\newpage
In doing so, the co-researchers were able to reflect on different ways their design could respond to the air quality challenges identified earlier in the project. This approach aligns with methods identified in previous co-design studies, whereby structured ideation and reflective selection were shown to enhance creative engagement and lead to more meaningful design outcomes \cite{Codner23}, \cite{Satu25}. 

\subsubsection{Prototyping}
\begin{figure}
\centering
  \includegraphics[width= 13.5cm]{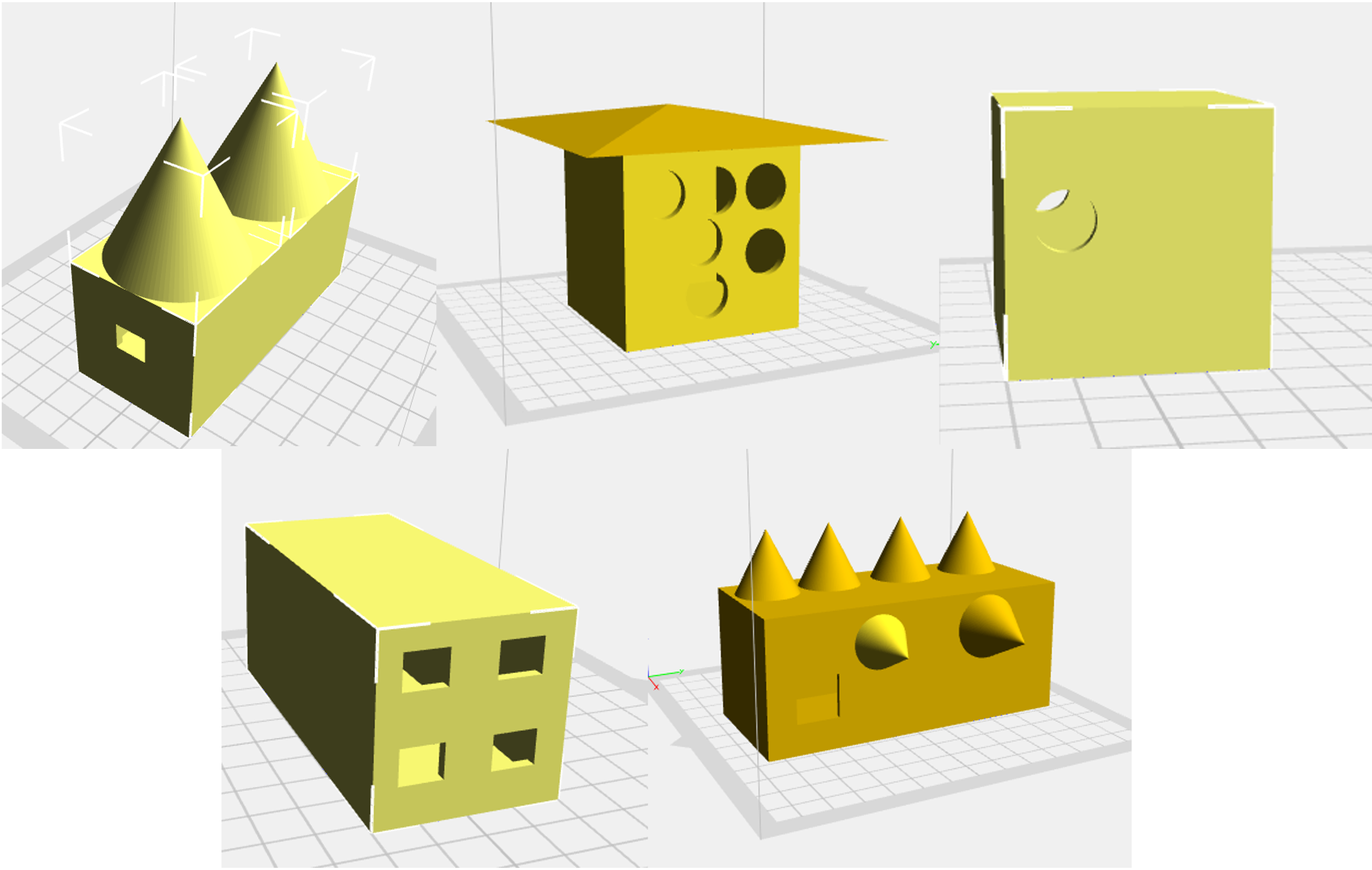}
  \caption{Early prototyping with 3D modeling tools}
  \label{fig:hardware interfaces}
\end{figure}

As part of the co-design process, the co-researchers actively participated in the conceptualisation and digital design of their air quality monitoring boxes as depicted at Figure \ref{fig:hardware interfaces}. Using three-dimensional modeling tools, they explored ideas about shape, size, and placement. These activities supported creative thinking and allowed participants to visualise their concepts in tangible form. Previous research highlights the importance of immersive and sensory activities such as physical 3D-printed objects in supporting inclusive participation \cite{Alex2025}.

\subsection{Stage 3: Co-Development}
The co-development phase focused on collaborative refinement between the co-researchers and integration of the air quality monitoring system, building upon the conceptual and prototyping work completed during the earlier stages. Following the digital design phase, the research team undertook the fabrication of high-fidelity prototypes using 3D printing technologies. Due to the technical complexity of this process; including the use of high-temperature equipment and extended machine operation co-researchers were not involved in printing of their designed prototypes. This transition from digital to physical prototyping enabled participants to engage with their designs in a more tangible way, promoting further discussion and refinement in subsequent sessions.

\subsubsection{Electronics and Coding}
In addition to designing the external physical appearance of the monitoring units, co-researchers were introduced to the electronic components used to collect environmental data. The monitoring platform was based on a Raspberry Pi connected to a range of environmental sensors capable of measuring air quality and other environmental conditions. Whilst the core electronic architecture had been prepared by the research team prior to the workshops, participants were actively involved in connecting sensors to the monitoring platform and exploring how the different components interacted to produce environmental measurements. 

Due to the age of the co-researchers and the complexity of developing electronic systems from first principles, a fully participatory approach to hardware design was not practical. Instead, workshop activities focused on developing an understanding of how sensors, power supplies and data connections formed part of a functioning monitoring system. Co-researchers were introduced to fundamental electronic concepts including power, ground and signal transmission, with discussions centered on how sensors communicate environmental measurements to the Raspberry Pi. Similar approaches have been adopted within participatory design projects where researchers provide technical guidance whilst participants contribute their knowledge, experiences and perspectives throughout the design process \cite{woodward2021}.

Hands-on activities encouraged participants to connect sensors using plug-and-play interfaces and observe environmental measurements in real time. These activities helped bridge the gap between abstract electronic concepts and their application within a real-world citizen science project. The coding aspects of the monitoring platform were introduced through demonstrations and group discussions rather than independent software development activities. Co-researchers were shown how software enabled communication between the Raspberry Pi and connected sensors, allowing environmental data to be collected, processed and stored. Discussions focused on what information should be recorded and how findings could be visualised and communicated to different audiences. The decision to use existing electronics and software was based on a previously developed and validated environmental monitoring platform \cite{Johnson2025}. By using an established sensing infrastructure, co-researchers were able to focus on co-design activities whilst still engaging with the underlying technologies.

\subsection{Stage 4: Action}
The final stage of the study focused on deploying the co-designed monitoring devices and using collected data to inform discussions on air quality within the school environment. The deployment and its outcomes are reported in Section 5.

\section{Findings}
This section reports the outcomes of the four-stage process across three areas: the design and deployment decisions made by co-researchers, their interpretation of the monitoring data, and the dissemination of findings to the school community. Their interpretation in relation to the research questions follows in the Discussion (Section 6).

\subsection{Prioritisation of local pollutants}
Through the Stage 1 discussions, co-researchers identified particulate matter (PM$_{2.5}$, PM$_{10}$ and NO$_2$) pollutants as being particularly relevant to their local environment due to their association with road traffic and urban air pollution. This subsequently informed the selection of sensors used within the monitoring platform.

\subsection{Design outputs and selection}
As part of the background research phase, the co-researchers created posters to present and reflect on their findings, helping to consolidate their understanding and communicate key insights to other stakeholders and researchers. Each co-researcher created three different design ideas, sketching their concepts using drawing templates and visual prompts, encouraging them to explore a range of possibilities. These sketches, as shown in Fig \ref{fig:three-step}, reflect the diversity of thought and the contextual relevance of their designs. After completing their three concepts, co-researchers chose one design to take forward. Although co-researchers were not involved in the fabrication of the high-fidelity prototypes, their design input guided the production of the enclosures, ensuring that the final prototypes reflected their ideas and preferences.

\newpage
\subsection{Deployment and interpretation of data}
\begin{figure}[h]
\centering
  \includegraphics[width= 14.5cm]{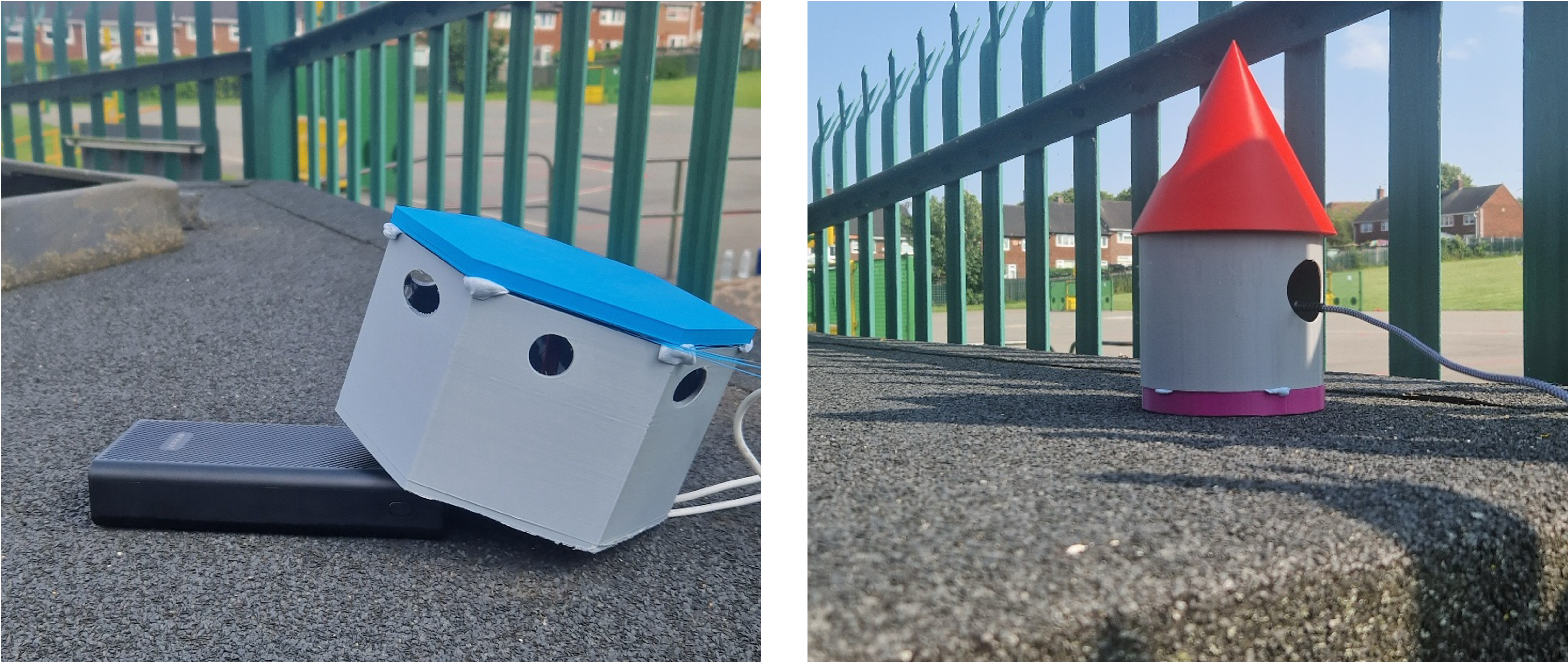}
  \caption{Co-designed air quality monitoring system deployed within the school environment}
  \label{fig:systemdeployed}
\end{figure}

Co-researchers contributed to decisions surrounding the deployment and use of the monitoring system within their school environment. Specifically, using prior research the co-researchers decided to place their monitors close to the perimeter fences. Figure \ref{fig:systemdeployed} depicts two co-designed devices deployed within the outdoor school environment, where they continuously measure PM$_{2.5}$, PM$_{10}$ and NO$_2$. 

The final design incorporated both the physical housing developed through the co-design workshops and the environmental sensing technologies explored throughout the project. The co-researchers reviewed and interpreted the environmental data through discussions and exploratory analysis. Specifically, this involved examining variations in pollutant concentrations and considering how these related to activities occurring within and around the school environment, particularly periods associated with increased traffic activity such as school drop-off and collection times.

\begin{figure}
\centering
  \includegraphics[width=14.5cm]{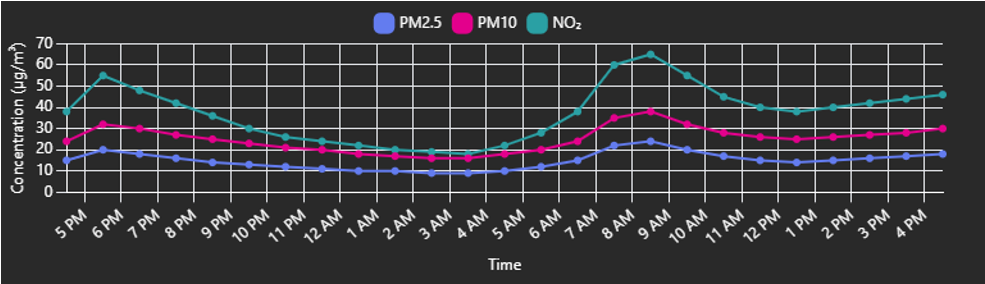}
  \caption{Example PM$_{2.5}$, PM$_{10}$ and NO$_2$ measurements collected during the deployment period.}
  \label{fig:airqualityresults}
\end{figure}

Figure \ref{fig:airqualityresults} presents example measurements of PM${2.5}$, PM${10}$ and NO$2$ recorded by the deployed monitoring systems. Specifically, the data demonstrate clear temporal variations in pollutant concentrations throughout the day. All three pollutants exhibit elevated concentrations during periods associated with school travel, with NO$2$ increasing from approximately 20 $\mu$g/m$^3$ at 5 AM to a peak of around 65 $\mu$g/m$^3$ at 9 AM. Similar patterns are observed for PM${2.5}$ and PM${10}$, which reach peak concentrations of approximately 24 $\mu$g/m$^3$ and 38 $\mu$g/m$^3$, respectively, during the morning period. Concentrations decline following the morning peak before remaining relatively stable throughout the afternoon. Importantly, these measured patterns align with the children's identification of traffic associated with school drop-off and collection as a key influence on local environmental conditions, providing empirical evidence that supports their observations and interpretations generated through the co-research process. The findings subsequently formed the basis of discussions regarding the impact of transport behaviour on air quality and opportunities to encourage in more sustainable travel choices. 

\section{Discussion} 
This study explored how a citizen science approach can be used to engage primary school children in the co-design, development and deployment of air quality monitoring technologies. The co-design methodology was selected based on previous citizen science research \cite{Robinson24}, providing opportunities for children to move beyond learning about environmental issues and actively contribute to their investigation. The discussion is organised around three contributions, each grounded in the findings reported in Section 5, which together respond to the two research questions.

First, the children generated contextual environmental knowledge, which recognises them as contributors to, and not only recipients of, the scientific process. A central takeaway from this study was the extent to which children became involved in the generation and interpretation of environmental knowledge within their own school environment. Through educational workshops, co-researchers explored common pollutants, including PM${2.5}$, PM${10}$ and NO$_2$, their sources and potential impacts on health and wellbeing. As the project progressed through Stages 2, 3 and 4, the children contributed not only to the design of the monitoring devices but also to decisions regarding deployment locations and the interpretation of environmental data.

The ability to collect and analyse data from their own school environment enabled children to connect environmental concepts with real-world observations. As reported in Section 5, the co-researchers prioritised the pollutants most relevant to their locality, informed where the devices were deployed, and contributing elevated concentrations to the school's daily routines such as drop-off and collection times. In doing so, the monitoring reflected how the school environment is actually used, enhancing its contextual relevance \cite{Kim20}. This approach parallels, at the school scale, the community-led sensor siting used in the Breathe London programme \cite{Catherine21}.

Second, the iterative structure supported increasingly sophisticated environmental reasoning.  Joining citizen science and co-design approaches together enabled an iterative project structure which supported the development of environmental reasoning beyond the traditional curriculum and awareness of air pollution. The children revisited environmental concepts in design, development, deployment and analysis of the air quality monitoring devices. Progression was also reflected through informal feedback from teaching staff and senior leaders, who described the project as "bringing the curriculum alive". Rather than a static single subject study, the children were able to apply areas of computer science, geography, and maths within the context of a real-world problem impacting their local community. We did not formally assess learning outcomes, so this progression is indicated by the children's outputs and staff reflections rather than measured; nonetheless it addresses the first research question, suggesting that the devices supported children in investigating outdoor pollution in ways that connected to, and extended beyond, classroom learning \cite{Ballard24}.

Third, citizen science functioned as a mechanism for youth environmental agency \cite{Ballard2024}. Whilst the project involved the deployment of monitoring devices and the collection of school-based environmental data, the value of the approach extends beyond these activities. The evidence and recommendations generated by participants provided a basis for discussions with school leaders regarding local air quality concerns and opportunities to encourage more sustainable  travel behaviour. In this, the co-designed monitoring systems function not only as tools for data collection but as mechanisms through which children investigated an issue relevant to their community, generated evidence about it, and contributed to wider environmental discussions. We note that this agency was enacted within the project, most visibly in the student-led community workshop reported in Section 5, rather than measured as an outcome, and its durability beyond the project is unknown. 

Collectively, these contributions answer the research questions: DIY monitoring devices supported children in investigating outdoor pollution and generating contextually meaningful insights (RQ1), and co-design positioned them as active knowledge contributors through the documented design, siting, interpretation and dissemination decisions reported in Section 5 (RQ2). Several limitations bound these claims. The study reports a single school in one city, with a co-researcher cohort whose recruitment is described in Section 3; learning outcomes were not formally assessed; and the monitoring data derive from low-cost sensors on a previously validated platform \cite{Johnson2025} without site-specific calibration, so pollutant patterns are treated as indicative rather than quantitative. Building on these contributions, future work could compare co-designed and researcher-led deployments to characterise more precisely what child participation adds to school-based environmental monitoring. 

\section{Conclusion}
This study applied a four-stage citizen science and co-design process, Education, Co-Design, Co-Development and Action, to the monitoring of air quality pollutants around a primary school.  
Children began the process by co-evolving the problem through research into air quality surrounding their school's local urban environment.

The study demonstrates how involving children throughout the development process can shape not only engagement with environmental monitoring, but the monitoring tools themselves and how and where they are deployed. In this case, children contributed their knowledge of the school environment to the design and siting of locally relevant monitoring devices, enabling data collection to reflect how those environments were actually used.

More than 300 children aged 7–11 were introduced to the project through a whole-school assembly, and a cohort of over 30 co-researchers took part across the design, development, deployment and dissemination stages over the course of one academic year.

Beyond producing locally relevant monitoring devices, the project illustrates how citizen science in primary schools can support children to investigate the environmental conditions of their own surroundings, generate evidence about them, and bring that evidence into community discussion. In doing so, it positions primary schools as valuable settings for broadening participation in environmental monitoring and demonstrates the contribution that co-design can make to the development of contextually relevant DIY monitoring tools.

\section*{Ethics Statement}
This study was approved by the Nottingham Trent University Ethics Committee (ID: 1883576).

\section*{Funding}
This work was funded by The Royal Society Partnership Grants Scheme (PG-S2-23-100053)

\bibliographystyle{tfp}
\bibliography{references}

\end{document}